\documentclass[pdflatex,sn-mathphys-num]{sn-jnl}
\usepackage{xr}   
\usepackage{hyperref}
\usepackage{siunitx}
\usepackage{xcolor}
\usepackage[normalem]{ulem}   

\newcommand{\add}[1]{#1}          
\newcommand{\del}[1]{\unskip}     

\usepackage{xr}   
\makeatletter
\newcommand*{\addFileDependency}[1]{%
  \typeout{(#1)}\@addtofilelist{#1}%
  \IfFileExists{#1}{}{\typeout{No file #1.}}}
\makeatother
\newcommand*{\myexternaldocument}[1]{%
  \externaldocument{#1}%
  \addFileDependency{#1.tex}%
  \addFileDependency{#1.aux}}
\myexternaldocument{si}  
\usepackage{graphicx}%
\usepackage{multirow}%
\usepackage{amsmath,amssymb,amsfonts}%
\usepackage{amsthm}%
\usepackage{mathrsfs}%
\usepackage[title]{appendix}%
\usepackage{xcolor}%
\usepackage{textcomp}%
\usepackage{manyfoot}%
\usepackage{booktabs}%
\usepackage{float}
\usepackage[final]{changes} 

\usepackage{algorithm2e}    
\SetKwProg{Init}{init}{}{}

\usepackage{algpseudocode}%
\usepackage{listings}%
\usepackage{booktabs}
\usepackage{siunitx}

\theoremstyle{thmstyleone}%

\theoremstyle{thmstyletwo}%

\theoremstyle{thmstylethree}%
\newtheorem{definition}{Definition}%

\begin{document}

\title[Article Title]{\hspace{2cm}
Bursty dynamics reveal \\hidden coordination without observable links}

\author*[1,2]{\fnm{Shahar} \sur{Somin}}\email{shahar.somin@biu.ac.il}

\author[1]{\fnm{Tom} \sur{Cohen}}
\author[1]{\fnm{Jeremy} \sur{Kepner}}
\author[1]{\fnm{Alex} \sur{Pentland}}

\affil[1]{ \orgname{MIT}, \orgaddress{\city{Cambridge}, \state{MA}, \country{USA}}}
\affil[2]{ \orgname{Bar-Ilan University}, \orgaddress{\city{Ramat-Gan}, \country{Israel}}}

\abstract{

Coordination in societies, markets and digital platforms is often inferred from \textit{observable} interaction networks.
However, real-world coordination often unfolds across different platforms and partially observed data sources, leaving little or no explicit connectivity to observe. 
This challenge may intensify as AI agents populate digital environments and pursue shared objectives without forming observable networks. 
Here, we show that coordination can be inferred from \textit{collaborative burstiness}: similar bursty activity dynamics among coordinating actors, even when direct links between them are sparse or entirely absent. 
Across empirical experiments, burstiness-based inference recovers coordinated groups within and across domains, outperforming structural models and time-series foundation models, and predicts 81\% of future group membership up to one year ahead despite substantial member turnover. 
We further introduce a generative model in which shocks propagate across implicitly connected domains through coordinating actors, producing collaborative burstiness. 
Simulations show that as intra-community structural density decreases, burstiness retrieves communities more accurately than structural models. 
These results establish shared bursty dynamics as a coordination signal when explicit connectivity is sparse, fragmented, or absent.

}
\maketitle


\newpage
\section{Introduction}
Coordination among actors underlies many processes in social, biological, and economic systems.
In online social systems, coordinated inauthentic behavior shapes public opinion through influence campaigns, rumors, and misinformation \cite{kumar2017army,shu2017fake,shu2019beyond,shu2020hierarchical}.
In biology, interactions among 
microorganisms have been shown to profoundly impact human health \cite{baishya2019selective,peters2012polymicrobial,baishya2021impact}. 
In finance, economic bubbles are sparked by coordinated actions \cite{sornette2023non,sornette2009stock,abreu2003bubbles}, market stability and integrity are violated by collusive trading practices, such as money laundering schemes and coordinated market manipulations \cite{kasa2019improving, viswanath2015strength}.
Furthermore, coordination among malicious actors during the planning stages of terror \cite{campedelli2021learning,desmarais2013forecasting, ashcroft2015detecting} and cyber attacks \cite{sridhar2011cyber,pasqualetti2013attack,khraisat2019survey} is central to successful execution, making early detection crucial for prevention and defense.
These challenges intensify as AI agents are increasingly deployed across digital platforms, where they may coordinate at unprecedented scale and speed, with consequences for information ecosystems, markets, online services, and system safety \cite{huang2026emergent, shapira2026agents,liu2024autonomous,ju2024flooding,hammond2025multi,qian2024scaling}.

Traditional content-based community and coordination detection methods \cite{alizadeh2020content,rheault2021efficient,im2020still,sahingoz2019machine} face growing limitations due to the shift toward encrypted platforms, which restrict access to user-generated content and private attributes. 
The widespread use of generative AI further amplifies this challenge by enabling rapid generation of diverse narratives, reducing the effectiveness of content-based approaches. 
Given these limitations, structure-based methods have become increasingly important for detecting coordination in content-restricted domains.
Prominent examples include structure-based community detection using \textit{observable} network connections \cite{blondel2008fast,raghavan2007near,girvan2002community}, as well as representation-learning \cite{wang2018graphgan,grover2016node2vec,perozzi2014deepwalk,velickovic2019deep} and graph-neural-network methods \cite{wang2021self,jia2019communitygan,michail2022detection,wei2024financial}, which exploit indirect connections and local topology. 
However, these methods struggle with fragmented or incomplete structural data. 
These challenges intensify in cross-platform settings, where coordinating entities inherently lack observable connections, leaving key coordination patterns undetectable by structure-based methodologies.

In this study, we examine whether coordination can be inferred even when explicit connections are sparse or absent, and content is inaccessible. 
We show that coordinating individuals exhibit similar bursty dynamics, enabling the recovery of coordinated groups both within a single platform and across platforms where activity is dispersed and explicit links between members are lacking. In a financial market experiment, our \add{inter-event} model achieves the strongest agreement with ground-truth communities, \add{resulting in} mean \add{Normalized Mutual Information (}NMI\add{)} of \del{0.68} \add{0.61}, outperforming the best structural and time-series foundation models (\add{mean} NMI of \del{0.64} \add{0.46} and \del{0.31} \add{0.29}, respectively).
It further enables the accurate prediction of the \del{coordinated} \add{coordinating} group members even after a year long, achieving an AUC of 0.63 and cumulative coverage of 81\%, despite substantial turnover in participating members. 

Next, we validate the model's generalizability and scalability, by evaluating its performance  across additional experimental settings, including detecting coordination on Twitter \add{social spambots (4910 profiles) and influence campaigns} (731 profiles) and on large-scale Telegram activity (14,409 profiles), where it outperforms all baselines. 
Lastly, we consider the setting where coordinated activity is distributed across different platforms or markets and no explicit connectivity across domains is available. 
In this setting, the inter-event bursty model outperforms competing baselines, increasing mean NMI from 0.28 to 0.50 for coordination detection across financial markets and from 0.32 to 0.55 across social-media platforms.

In order to explain the mechanisms behind the emergence of collaborative burstiness we propose a generative model. 
We model the manner in which “real-world" coordinating individuals implicitly link otherwise disconnected domains, following a \textit{network-of-networks} framework \cite{kenett2014network,gao2014single,gao2011robustness}.  
This allows external shocks to propagate across platforms and trigger timely responses, 
giving rise to aligned bursty activity across community members, even when their interactions are not directly observed. 
While earlier studies attributed bursty dynamics primarily to internal, individual-level mechanisms \cite{barabasi2005origin,vazquez2006modeling,gabrielli2007invasion}, our model instead suggests an environmentally driven process which induces aligned bursty responses across coordinating actors. 
Model simulations show that when observable community structure is not sufficiently dense, coordination is more effectively detected through collaborative burstiness than through structural or temporal methods. 
Together, these results extend the theoretical foundations of coordination and provide a practical route for detecting hidden communities in encrypted, fragmented, and cross-platform environments.

\section{Results}

In this study, we aim to detect coordination between individuals, even when explicit \textit{observable} connections between them are sparse or entirely absent. 
To this end, we analyze individual bursty dynamics, defined by the sequence of inter-event times between consecutive activities, and construct for each individual an empirical inter-event time distribution (see formal definition in Section \ref{sec:methods}). 
We compute pairwise similarities between individuals based on the distance between their inter-event time distributions:
\begin{definition}
    Let $G_{\tau}=(V_{\tau},E_{\tau})$ be a transactional network snapshot within time period $[\tau, \tau+\Delta]$. 
For each $v \in V_\tau$, let 
$Q_\tau^v$ denote the empirical cumulative distribution function of its inter-event times within $[\tau,\tau+\Delta]$.
Pairwise bursty similarity between two individuals is estimated according to the Kolmogorov-Smirnov (KS) distance between their distributions:  
\begin{equation}
    S_{\tau}(u,v) = 1 - \sup_{x} |Q^{u}_{\tau}(x)-Q^{v}_{\tau}(x)|
\end{equation}
\end{definition}

We propose the \textit{inter-event bursty model} which infers coordination from similarities between nodes' inter-event time distributions rather than from their observed interactions. 
It is formally defined as follows:

\begin{definition}[The inter-event bursty model]\label{def:def2_bursty_model}
Let $G_{\tau}=(V_{\tau},E_{\tau})$ be a transactional network snapshot observed over the time period $[\tau,\tau+\Delta]$, and let $Q^{u}_{\tau}$ empirical cumulative distribution
function of the inter-event times of node $u\in V_{\tau}$ within this period. 
The inter-event bursty model is the mapping:
\[
\mathcal{B}_{\mathcal{P},\add{m}}:
\left(G_{\tau},\{Q^{u}_{\tau}\}_{u\in V_{\tau}}\right)
\longmapsto
\Pi(V_{\tau}),
\]
where $\Pi(V_{\tau})$ is the set of all partitions of $V_{\tau}$, $\mathcal{P}$ is a community-partitioning algorithm \add{and $m$ is the number of node pairs the model retains.}. 
The model constructs the weighted bursty-similarity network:
\[
G_\tau^{\mathrm{sim}}=(V_\tau,E_\tau^{\mathrm{sim}},w_\tau^{\mathrm{sim}}),
\qquad
w_\tau^{\mathrm{sim}}(u,v)=S_\tau(u,v),
\]
where $E_\tau^{\mathrm{sim}}$ contains \add{the }$m$ \del{$= |E_\tau|$} node pairs $(u,v)$ with the highest similarity scores $S_\tau(u,v)$.
The inferred coordinated groups are then given by:
\[
\mathcal{B}_{\mathcal{P}, \add{m}}
\left(G_\tau,\{\mathcal{T}_{u,\tau}\}_{u\in V_\tau}\right)
=
\mathcal{P}(G_\tau^{\mathrm{sim}}).
\]
\end{definition}

\begin{figure}[h!]
\centering
\vspace{-5pt}
\includegraphics[width=0.98
\textwidth]{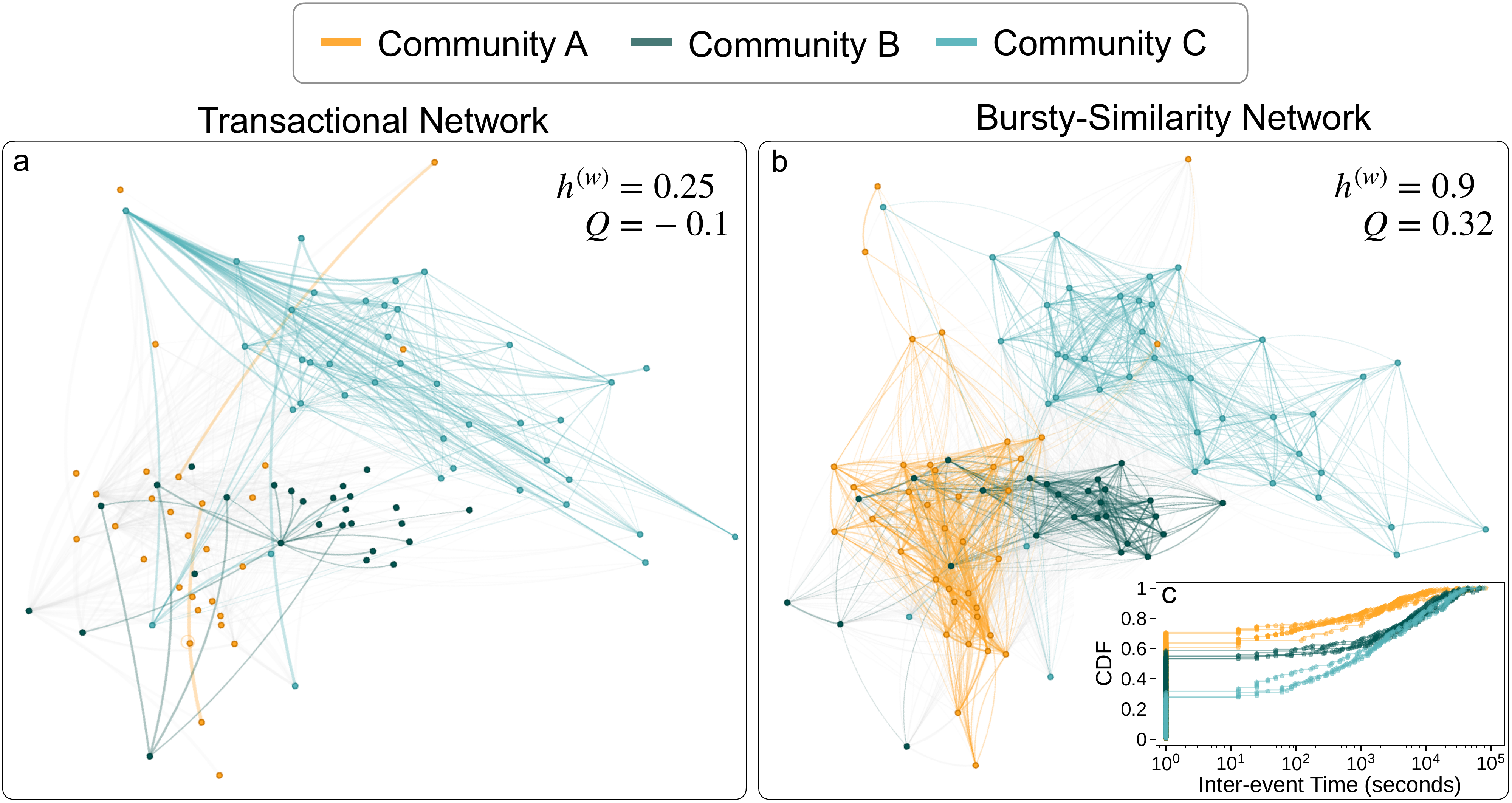}
\caption{
\textbf{Comparison between transactional and bursty-similarity networks.}
Node colors denote ground-truth community labels.
(a) Transactional network constructed from explicit interactions between individuals. 
Community separation is limited, reflected by low homophily ($h^{(w)} = 0.25$) and modularity ($Q = -0.1$).
(b) Bursty-similarity network constructed by connecting individuals by similarity between their inter-event time distributions. Edge count is matched to the transactional network. Community separation increases ($h^{(w)} = 0.9$, $Q = 0.32$).
(c) Cumulative inter-event time distributions used to compute pairwise similarities.
Together, the panels illustrate coordinated groups could be better detected through their members bursty dynamics than by their explicit connections.
}
\label{fig:trans_ks_nets}
        \vspace{-0.4cm}
\end{figure}

We postulate that coordination among real-world community members leaves a measurable signature in their temporal activity patterns.
The motivation to this hypothesis is illustrated in
Fig. \ref{fig:trans_ks_nets}, showing two types of networks, both built on data from a financial marketplace (see Section \ref{sec:methods} for details), where node colors denote ground-truth community labels:
\begin{enumerate}
    \item The first network is the transactional network, manifesting explicit trading connections between the nodes (Fig. \ref{fig:trans_ks_nets}a).
    \item The second network is the inferred bursty-similarity network (Fig. \ref{fig:trans_ks_nets}b), where edges are defined by similarity between individuals’ inter-event time distributions (Fig. \ref{fig:trans_ks_nets}c). \add{To compare the two networks at equal density, the number of retained node pairs is set to the number of transactional edges $(m = |E_{\tau}|)$.}
\end{enumerate}
 
Although part of the coordinated structure is visible in the transactional network, community separation remains incomplete (homophily $h^{(w)} = 0.25$ and modularity $Q = -0.1$), indicating that direct links alone provide only partial evidence of coordinated groups.
The inferred bursty-similarity network, however, yields substantially stronger separation of the coordinating groups ($h^{(w)} = 0.9$, $Q = 0.32$). 
These results show that coordinated groups can remain only weakly resolved by explicit structural connectivity, while similarities in bursty dynamics might provide a considerably stronger coordination signal.

\subsection*{Coordination within a single domain}
We begin by evaluating coordination detection within a single domain. 
Specifically, we analyze the effectiveness of the inter-event bursty model in detecting coordinating groups using \del{three} \add{four} experimental settings:
First, we evaluate coordination detection within a financial trading market, on top of the Ethereum Blockchain \cite{buterin2014next, somin2025crypto, somin2022remaining,somin2022beyond}.  Ground truth for this experiment was established by known wallets pertaining to the same service provider \cite{somin2025crypto} (see Section \ref{sec:methods} for details).
We run 5 weekly experiments consisting of $121$ individual accounts pertaining to $4$ different communities, participating in a total of $99,756$ transactions. 
Second, we evaluate detection within the Telegram social platform, with ground truth based on participation in the same Telegram channel. 
We run 8 weekly experiments, encompassing the activity of $14,409$ profiles pertaining to $4$ different communities, participating in a total of $378,487$ posts.
\del{Lastly} \add{Third}, we evaluate the detection within Twitter (X). 
Ground truth is based on Twitter's labels for profiles participating in state-influence campaigns \cite{seckin2025labeled}, each campaign standing for a different coordinating group. 
We run 6 monthly experiments, consisting of $731$ profiles pertaining to $4$ different state campaigns, participating in $361,734$ posts.  
\add{Lastly, we evaluate the detection of social spambots on Twitter (X) \cite{cresci2017paradigm}.
Ground truth is based on three labeled groups of spambots, each promoting a different target.
We run 9 monthly experiments, consisting of $4,910$ profiles pertaining to $3$ different spambot groups, participating in $3,089,418$ posts.}

\begin{figure}[h!]
\centering
\vspace{-5pt}
\includegraphics[width=0.99
\textwidth]{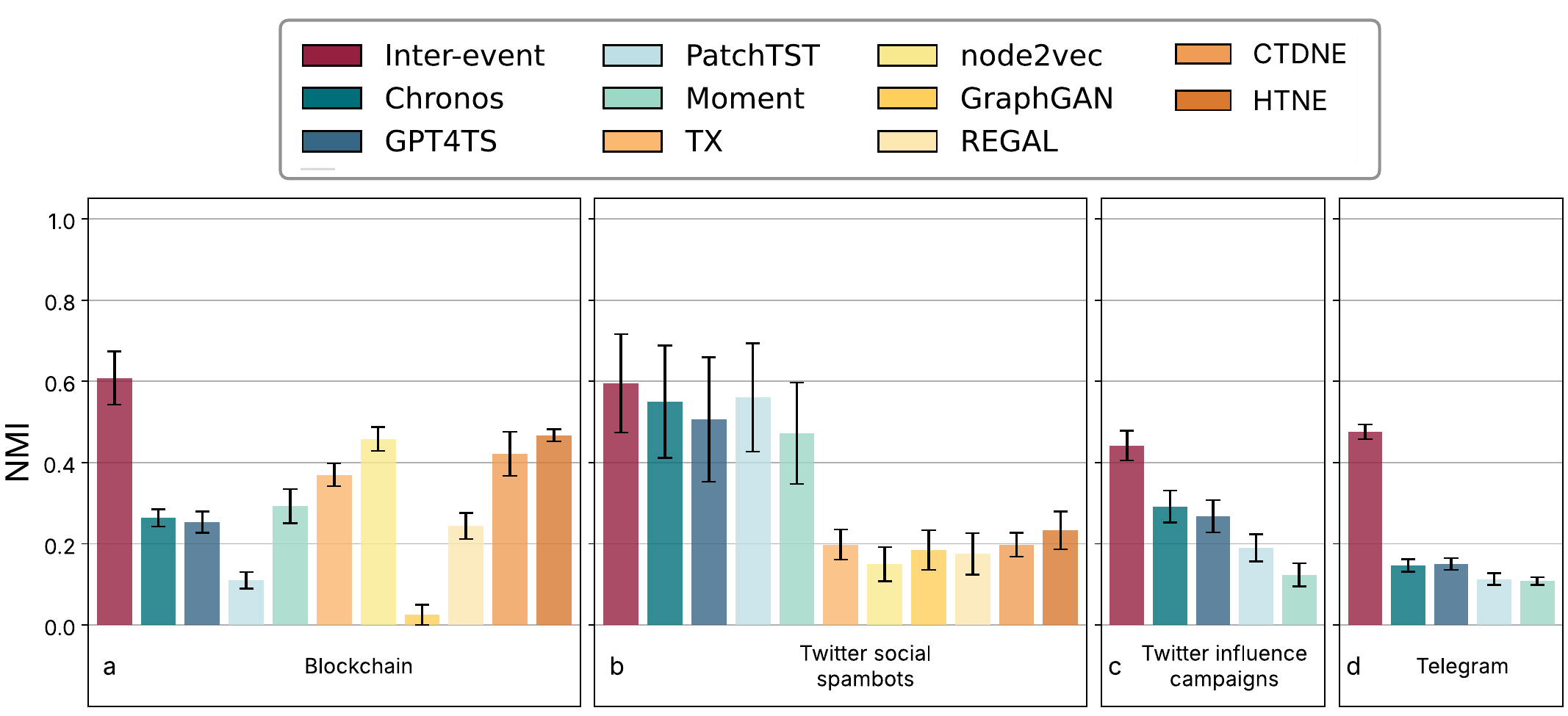}
\caption{\textbf{Coordination detection within a single-platform.}
Normalized mutual information (NMI) obtained by the inter-event bursty model, structural models (TX stands for Louvain clustering applied directly on the weighted transactions network), and temporal foundation models over \del{three} \add{four} independent experiments: \textbf{a}, Ethereum Blockchain; \textbf{b}, \add{Twitter social spambots;}
\textbf{c} Twitter \add{influence campaigns;}, \textbf{d}, Telegram. 
Bars represent mean performance across repeated experiments, and error bars indicate the standard error. 
The inter-event bursty model consistently outperforms the temporal models across all experiments. 
\add{In both experiments that include structural models, it also exceeds every structural model.}
\del{In the financial experiments it also outperforms most of the examined structural models.} 
}
\label{fig:Fig2_Tw_Tel_block_pr_auc_comparison_sota}
        \vspace{-0.4cm}
\end{figure}

In the experiments below, the partitioning algorithm $\mathcal{P}$ is the Louvain \cite{blondel2008fast} algorithm \add{and the bursty-similarity network of every model includes all node pairs}. 
\del{Robustness to alternative partitioning methods (Leiden \cite{traag2019louvain}, Infomap \cite{rosvall2008maps}, Spectral \cite{ng2001spectral}) is reported in supplementary table \ref{tab:partition_compare}}
 We compare the inter-event model with temporal foundation models \cite{zhou2023one,nie2023a,ansari2024chronos,goswami2024moment}. 
  In the financial \del{data experiment only, } \add{and spambots experiments,} where structural data exists, we additionally compare it with structural models \cite{grover2016node2vec,wang2018graphgan, heimann2018regal,zuo2018embedding,nguyen2018continuous} (see Section \ref{sec:methods} for further details regarding baseline models).
  Fig. ~\ref{fig:Fig2_Tw_Tel_block_pr_auc_comparison_sota} presents the partitioning performance (\add{Normalized Mutual Information (}NMI\add{)}) over the \del{three} \add{four} experiments. 
In the financial experiment, the inter-event bursty model significantly outperforms the temporal foundation models \add{($p \leq 0.003$, Supplementary table \ref{tab:single_blockchain_perf})}. 
It further \add{significantly} outperforms \del{most} \add{all} structural models \add{($p \leq 0.011$)}, \del{remaining comparable only to Node2Vec}.
\add{In the spambots experiment it significantly outperforms both structural and temporal baselines ($p \leq 0.01$, Supplementary table \ref{tab:single_spambots_perf}).}
In \del{Twitter} \add{the influence campaign} and Telegram \add{experiments}, where structural data is unavailable, it \del{consistently} \add{significantly} outperforms all evaluated temporal foundation models \add{($p\leq 0.001$, Supplementary Tables \ref{tab:single_telegram_perf} and \ref{tab:single_twitter_perf})}. 
\add{In addition, the Adjusted Rand Index (}ARI\add{)}, ROC-AUC \add{and} PR-AUC \del{, modularity and homophily} measures for these datasets \add{accompanied by their respective statistical significance analysis} are reported in supplementary tables \add{\ref{tab:single_blockchain_perf}, \ref{tab:single_twitter_perf}, \ref{tab:single_telegram_perf}, and \ref{tab:single_spambots_perf}.}
\del{where the inter-event bursty model is consistently ranked first or second across all metrics and examined datasets.}. 
\add{Modularity and homophily as a function of the network density $m$ are shown in Supplementary Fig. \ref{fig:SI_mod_hom}.
} 
\add{Across these five metrics and the four datasets, the inter-event bursty model significantly outperforms the competing model in $89\%$ of the pairwise comparisons  ($p<0.05$).}

\add{
To test whether the detected groups reflect coordination rather than activity properties that independent accounts may share, such as similar activity rates or similar circadian and day-of-week patterns, we compare the inter-event bursty model with three null models (Supplementary Section \ref{sec:SI_controls}). 
Each null model keeps one of these properties for every account and removes any dependence between the activity times of different accounts. 
To separate the activity rate from the shape of the inter-event time distribution, a third null model rescales the inter-event times of every account to a common mean. 
The inter-event bursty model scores higher than all three null models in every experiment, indicating that no single property kept by a null model explains the detected groups.
}

\add{Sensitivity 
to the network density $m$ and to the Louvain resolution parameter are presented in supplementary Figs. \ref{fig:single_density} and \ref{fig:single_resolution}, respectively. 
With Louvain partitioning, in all four experiments, the inter-event bursty model achieves the highest NMI for networks that retain $m\geq 2\%$ of the node pairs, and for Louvain resolutions of $0.75 \leq \gamma \leq 1.5$.}
Sensitivity to alternative partitioning methods (Leiden \cite{traag2019louvain}, Infomap \cite{rosvall2008maps}, Spectral \cite{qin2013regularized}) is reported in supplementary \add{Fig. \ref{fig:single_partitioners}
}\del{table \ref{tab:partition_compare}}.
\add{Under these partitioning methods, and for networks that retain between $2\%$ and $100\%$ of the node pairs, the inter-event bursty model significantly outperforms the competing models in $86\%$ of the pairwise comparisons, and no baseline significantly outperforms it.}
Notably, this \del{pattern} \add{performance} remains consistent despite the substantial variation in dataset scale, spanning from hundreds (Blockchain) to more than ten thousand active profiles (Telegram),
\del{These results indicate} \add{indicating} that bursty dynamics provide a robust signal of latent coordination within distinct single-platform settings.

\subsection*{Predictive ability}

An inherent property of coordinated groups is that they evolve: participants may leave, rejoin, or emerge only at later stages. 
Specifically, in the datasets we have analyzed, a non-trivial fraction of users belonging to a community at $t_0+\Delta t$ were not active at $t_0$  (see supplementary Fig. \ref{fig:novalty_dynamics}a).
This indicates that predicting future community members is not reducible to merely tracking static membership over time. 
Therefore, we wish to verify whether bursty dynamics could also be predictive of future group membership, despite this substantial turnover in the participating members.
To this end, we formally define the \textit{predictive similarity network} as:

\begin{figure}[H]
\centering
\vspace{-5pt}
\includegraphics[width=0.97
\textwidth]{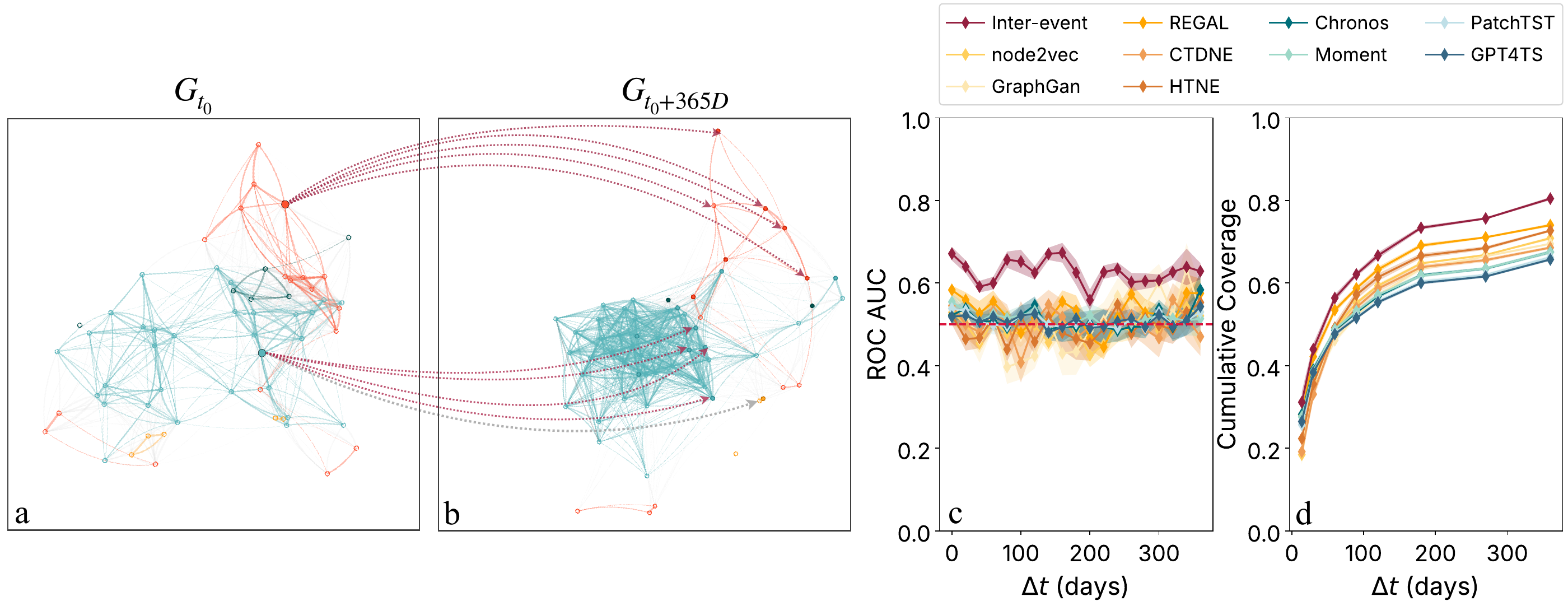}
\caption{\textbf{Predictive framework and performance.}
Panels \textbf{a,b} present the predictive setting for a reference time $t_0$ and horizon $\Delta t=365$ days. Red edges denote a subset of the predictive edges.
Panel \textbf{c} shows the dynamics of the ROC-AUC along time, for the inter-event bursty model compared with structural and temporal models. 
The bursty model consistently outperforms baselines. 
Panel \textbf{d} presents the average cumulative coverage as a function of prediction horizon $\Delta t$, showing earlier and broader recovery of community members by the inter-event bursty model. 
Standard error is illustrated by shaded bands.
}
\label{fig:prediction}
        \vspace{-0.4cm}
\end{figure}

\begin{definition}[Predictive similarity network]
Given time $\tau$ and time-delta $\Delta t$, let the corresponding
network snapshots be
$G_{\tau}=(V_{\tau},E_{\tau})$ and $G_{\tau+\Delta t}=(V_{\tau+\Delta t},E_{\tau+\Delta t})$.
For each $u\in V_{\tau}$ and $v\in V_{\tau+\Delta t}$ define their similarity weight:
\[
w(u,v) = 1-KS(u,v)
\]
where $KS(u,v)$ denotes the Kolmogorov–Smirnov distance between their inter-event time distributions. 
The predictive similarity network is the directed bipartite graph:
\[
H_{\tau,\Delta t}^{(k)}=(V_{\tau},V_{\tau+\Delta t},E_k),
\]
in which each node $u\in V_{\tau}$ is connected to the $k$ nodes
$v\in V_{\tau+\Delta t}$ having the largest similarity scores $w(u,v)$:
\[
E_k=\{(u,v): v \text{ is among the top-$k$ neighbors of } u
\text{ according to } w(u,v)\}.
\]
\end{definition}

We assume that the ground truth labels in time $\tau$ are known and evaluate whether they are sufficient to infer group membership at time $\tau+\Delta t$ through bursty similarity alone.
Specifically, we wish to predict the label of each node in the future network $v\in V_{\tau+\Delta t}$ by the following prediction rule:
\begin{definition}[Prediction rule]
Let $H_{\tau,\Delta t}^{(k)}=(V_{\tau},V_{\tau+\Delta t},E_k)$ be the predictive similarity network
and let $f:V_{\tau}\rightarrow Y_{\tau}$ denote the ground-truth community mapping at time $\tau$.
Given a future node $v\in V_{\tau+\Delta t}$ we predict its label by the weighted majority voting over incoming edges in $E_k$:
\[
\hat{f}(v)=
\arg\max_{\hat{y}\in Y_{\tau}}
\sum_{\substack{u\in V_{\tau}:\\(u,v)\in E_k}}
w(u,v)\,\mathbf{1}\!\left[f(u)=\hat{y}\right],
\qquad v\in V_{\tau+\Delta t}.
\]
In case $v\in V_{\tau+\Delta t}$ has no incoming edges in $E_k$, the prediction defaults to the label of the
most similar node $u\in V_{\tau}$.
\label{def:prediction_rule}
\end{definition}

Fig. \ref{fig:prediction}a, b depict the predictive network for a given time $t_0$ and $\Delta t=365$ days. 
The red edges across the panels stand for a subset of $E_k$ for the corresponding predictive similarity network $H_{t_0, 365}^k, \,k=5$.
Fig. \ref{fig:prediction}c shows the ROC-AUC obtained by the inter-event bursty model and competing structural and temporal baselines across for different $\Delta t$ throughout an entire year.
The inter-event bursty model consistently achieves the highest ROC-AUC across the full temporal range, despite the increasing difficulty of the prediction task. 
PR-AUC, NMI and ARI are reported in supplementary tables \ref{tab:si_short_term_pred}, \ref{tab:si_mid_term_pred} and  \ref{tab:si_long_term_pred}.
In addition, we examine the cumulative coverage in order to evaluate whether additional future members continue to become identifiable as the prediction horizon expands. 
Fig. \ref{fig:prediction}d shows that the inter-event bursty model recovers a broader portion of the future target space, and does so earlier, than both structural embedding methods and temporal foundation models.
Consistent with this, the inter-event model remains strongest when evaluation is restricted to new joiners only, namely users belonging to the target community at $t_0+\Delta t$ but absent from the same community at $t_0$ (see supplementary Fig. \ref{fig:novalty_dynamics}b).

\subsection*{Coordination across different domains}

An important challenge in detecting coordinated behavior is that participants may operate across different platforms, leaving no explicit interaction network to observe. 
This setting is considerably harder than the single domain case, not only due to the absence of explicit connectivity, but also since the same underlying coordination may be affected by platform-specific activity dynamics. 
In this section, we extend our analysis to a multi domain setting and test whether the inter-event bursty model can recover coordinated groups across domains.

\begin{figure}[h!]
\centering
\vspace{-5pt}
\includegraphics[width=0.97
\textwidth]{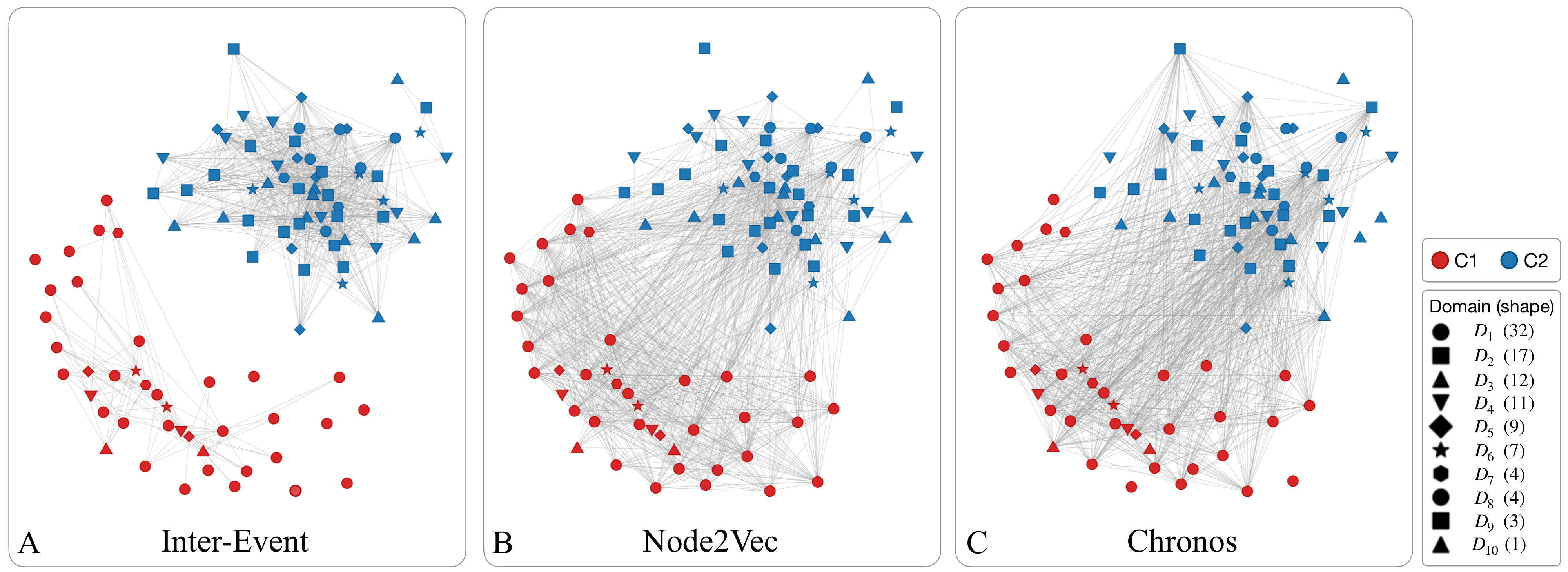}
\caption{
Similarity networks for a representative subset of the financial cross-market dataset, comprising the largest two communities across ten financial markets. 
Panels show similarity networks constructed from (A) inter-event distributions, (B) node2vec embeddings, and (C) Chronos embeddings.
Nodes represent user-domain pairs, colors indicate ground-truth communities (C1, red; C2, blue) and node shapes indicate the different market domains ($D_1$ - $D_{10}$, counts are given in the legend). 
In each panel, the same number of top-ranked similarity edges is retained. The same node layout is used across panels to enable direct visual comparison of the recovered organization. 
The inter-event representation recovers a clearer separation between the ground truth communities than the structural and temporal baselines.
}
\label{fig:cross_domain_networks_plot}
       
\end{figure}

\begin{figure}[H]
\centering

\includegraphics[width=0.97
\textwidth]{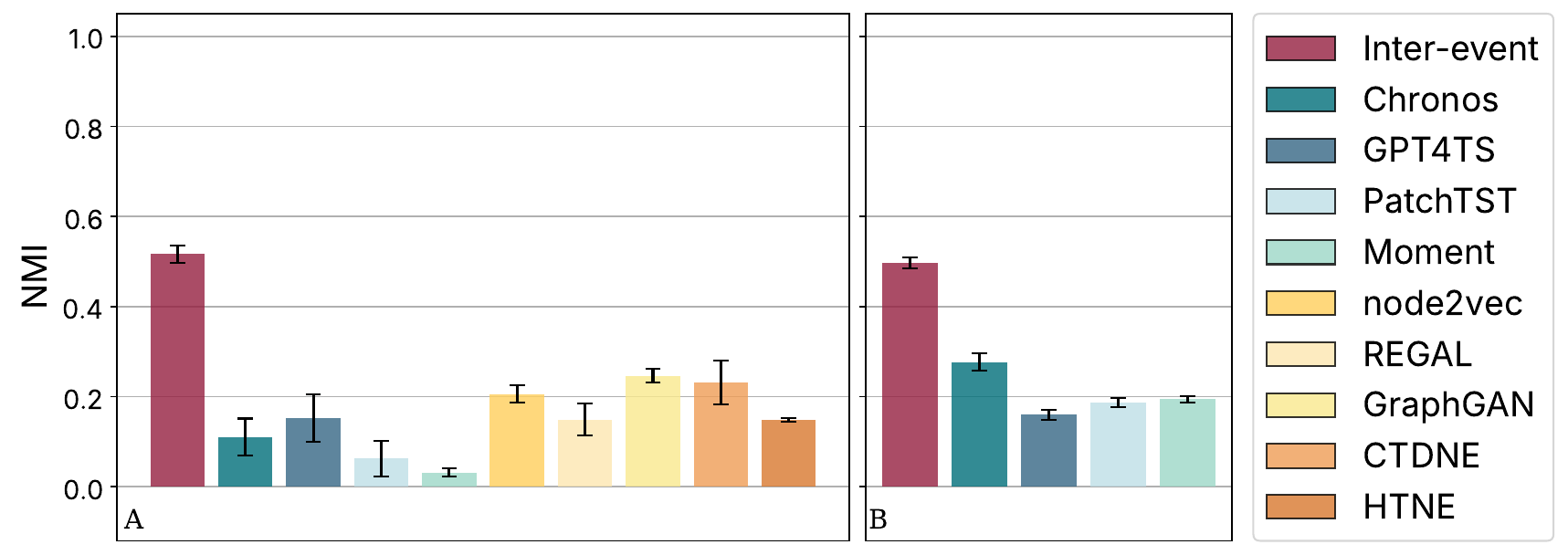}
\caption{\textbf{Performance evaluation for the cross domain coordination detection.}
Panels a,b present the Normalized mutual information for community detection across the different financial markets and across the social platforms, respectively.
The inter-event bursty model outperforms all temporal (blue-shaded) and structural (yellow-shaded) models in both experiments. 
}
\label{fig:fig2_perf}
        \vspace{-0.4cm}
\end{figure}

To this end, we consider two experimental settings for cross-domain community detection.
First, we evaluate the community detection performance across different financial trading markets.
We run five weekly experiments, examining $4$ communities encompassing the weekly trades of $97$ users, transacting on $12$ different financial trading markets, on top of the Ethereum Blockchain.
The second experimental setting encompasses community detection across social media platforms. 
In this setting, we examine $32$ communities, encompassing the weekly posts of $124$ users, on top of Twitter, Telegram and Instagram platforms. 
For each setting, we construct bursty similarity networks, in which nodes represent user–domain pairs and weighted edges encode pairwise similarity between node-level representations. 
We compare the inter-event burst model to temporal and structural baseline models. 
Importantly, since explicit cross-domain edges are absent by construction, structural models compute embeddings learned separately within each domain, and cross-domain comparisons are then performed through similarities between these embeddings.

Fig. \ref{fig:cross_domain_networks_plot} shows a representative example of the different similarity networks from the financial-trading setting. 
Here we consider the two largest communities in the dataset, where node color is based on ground truth labels, and node shape indicates the financial market where a given node acted.  
Notably, the inter-event bursty model better separates the coordinating groups across domains, compared to temporal and structural models, which exhibit greater inter-group mixing.
We next measure the overall performance of the inter-event model for both experimental settings. 
Fig. \ref{fig:fig2_perf}a, b presents the average NMI of the inter-event model (red) for cross-financial and cross-social settings, respectively. 
Encouragingly, the inter-event bursty model achieves better performance in detecting cross-domain communities compared to structure-based \cite{grover2016node2vec,heimann2018regal,wang2018graphgan} and temporal models \cite{goswami2024moment,ansari2024chronos,nie2023a,jin2024timellm} (consider further analysis in Supplementary tables \ref{tab:partition_compare_nmi} and \ref{tab:partition_compare_ari}).
Our results demonstrate that individual bursty dynamics provide a robust community signature despite the lack of explicit connections between its members.

\subsection*{Generative model for collaborative burstiness formation}

To examine both how collaborative burstiness can arise from latent coordination and under what conditions it becomes more informative than observable structure, we introduce a generative model following a network-of-networks framework \cite{kenett2014network, gao2014single, gao2011robustness}. 
The model represents latent coordination through a block model $A_w$, in which each community forms a weighted block reflecting the strength of coordination among its members. 
Conditioned on an active source, target nodes are selected following the degree-corrected block-model formulation of \cite{karrer2011stochastic}. 
Specifically, the parameter $\lambda\in [0,1]$
controls the extent to which generated edges follow the latent community structure rather than random connectivity. 
In both cases, target selection is biased toward higher-degree nodes.
The key extension introduced here lies in the source-selection process. 
A source node is activated with probability determined by the time elapsed since its own last activity and that of other members in its community. 
This temporal extension captures the possibility that coordinated actors trigger one another into action. 
An outline of the generative process is provided in Supplementary Algorithm \ref{alg:BC_SBM}.

\begin{figure}[H]
\centering
\vspace{-1pt}
\includegraphics[width=0.95
\textwidth]{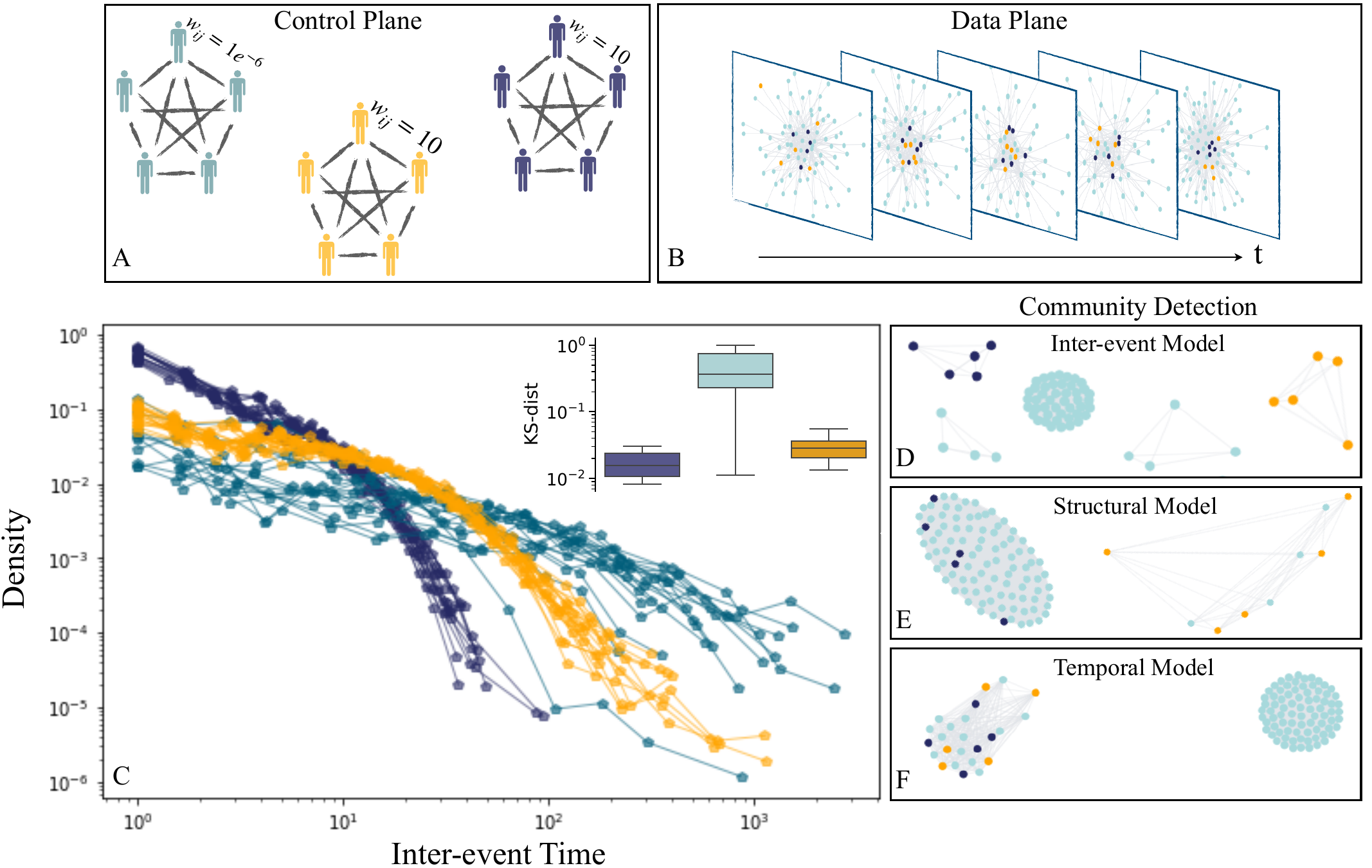}
\caption{\textbf{Generative model simulations.}
        \textbf{a.} Simulation control plane, encompassing three communities of varying weights.
        \textbf{b.} Temporal networks in the data plane, resulting from generative model simulations.    
        \textbf{c.} Inter-event distributions of individual community members, colors indicating community membership. Inset presents a box plot of pairwise KS distances between members' inter-event distributions, with colors indicating the originating community. 
        The highest-weighted communities (yellow and purple) present highest similarities between inter-event time distributions.
        \textbf{d, e, f.}
        Simulation communities detection by the bursty, structural and temporal models, correspondingly. Bursty model better separates the three communities.}\label{fig:fig3_simulations}
\end{figure}

We generate synthetic networks using the proposed model.
We consider a setting of three coordinating groups in the control plane, as illustrated in Fig.\ref{fig:fig3_simulations}a.  
Two groups are assigned with strong within-community weights ($A_w^{ij}=10$), while a third is assigned weak within-community weights ($A_w^{ij}=10^{-6}$). 
We perform 15 simulations, each comprising  $10,000$ iterations, and record both the final data-plane network $G_i=(V_i,E_i)$ and the activation times $T_v$ of each node $v\in V_i$ (Fig.~\ref{fig:fig3_simulations}b). Fig.~\ref{fig:fig3_simulations}c shows the resulting inter-event distributions for individual nodes, colored by their latent community assignment. 
Members of the strongly coupled groups exhibit lower pairwise KS distances than members of the weakly coupled group (Fig.~\ref{fig:fig3_simulations}c, inset), indicating stronger bursty similarity induced by latent coordination. 
We then evaluate whether different methods can recover the planted control-plane communities from the generated data-plane activity. 
Fig.~\ref{fig:fig3_simulations}d--f show that the inter-event bursty model more accurately recovers the latent communities than structural and temporal baselines, with broader comparisons to additional methods provided in supplementary Table \ref{tab:simulation_sota_nmi}.

\begin{wrapfigure}{R}{0.45\textwidth} 
    \centering
    \vspace{-0.7cm}
\includegraphics[width=0.45\textwidth]{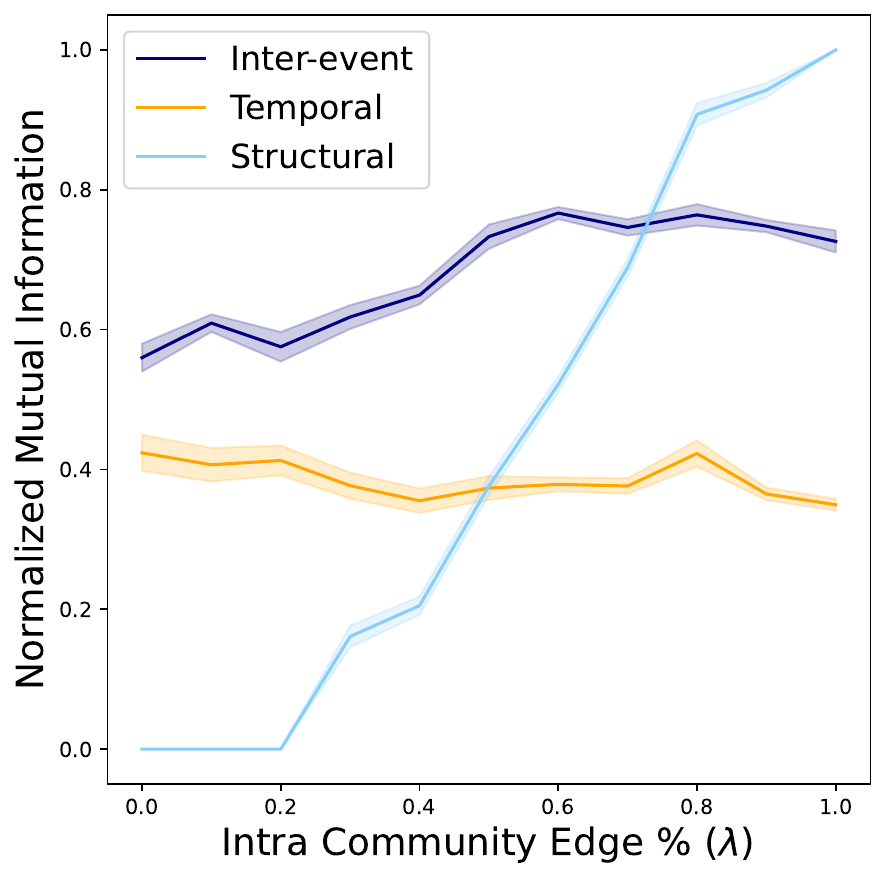}
\vspace{-0.3cm}
\caption{\textbf{The effect of explicit intra-community density on community detection.}
Comparison of community detection performance for the inter-event bursty model (purple curve), temporal (orange curve) and structural (light blue curve) models, and their dependence on intra-community edge percentage. 
The inter-event bursty model significantly outperforms baselines when less than $70\%$ of edges in the data plane are between community members. 
}\label{fig:fig4_sim_nmi_vs_lambda}
\end{wrapfigure}

This framework also provides a controlled setting for characterizing when bursty dynamics become more informative than observable structure. 
Specifically, we examine how community detection performance varies with the density of intra-community edges in the generated data plane. 
Fig.~\ref{fig:fig4_sim_nmi_vs_lambda} compares the community detection performance of the inter-event bursty model to structural and temporal baselines as a function of $\lambda$. 
The parameter $\lambda$ controls how strongly latent communities are reflected in observable data-plane edges while leaving the control-plane organization fixed.
Notably, structural methods perform best when communities are densely connected in the data plane ($\lambda \geq 0.7$), while the inter-event bursty model outperforms both structural and temporal baselines once observable community structure becomes weaker (less than $70\%$ of the edges are between group members, $\lambda < 0.7$). 
These results suggest a boundary between structural and temporal detectability.
Communities are recoverable from explicit connectivity when observable within-community links are dense.
When this connectivity is sparse or fragmented, structural evidence deteriorates, whereas collaborative burstiness continues to expose the underlying community organization.

\section{Discussion}
This study showed that latent coordinating groups can be recovered from bursty dynamics even when coordination is only weakly reflected in observable connectivity. 
Across financial and social-media settings, the inter-event model consistently identified coordinated groups more accurately than competing temporal and structural baselines (Fig. \ref{fig:Fig2_Tw_Tel_block_pr_auc_comparison_sota}), and remained effective in cross-domain settings where explicit links between members were absent (Fig. \ref{fig:fig2_perf}). 
Beyond recovering existing communities, the predictive analysis demonstrated that bursty similarity carries future information about coordinated group evolution, including for newly joining members (Fig. \ref{fig:prediction} and Supplementary Fig. \ref{fig:novalty_dynamics}). 
Together, these results indicate that collaborative burstiness provides a complementary signal for uncovering hidden coordination when explicit structure is sparse, fragmented, or unavailable.

In order to explain how coordination gives rise to temporal signatures, we proposed a generative model framed through the \textit{network-of-networks} \cite{kenett2014network,gao2014single, gao2011robustness} formalism.
In this model, coordinating individuals act as bridges between domains that are otherwise disconnected, creating implicit cross-domain connections that are not directly observed in the data.
Activity is governed by a \textit{memory-decay} mechanism, in which recent activity among members of a coordinating group increases the likelihood of subsequent activity by other group members.
Together, these components allow influence to propagate across implicitly connected domains and trigger responses among coordinating individuals.
This modeling framework differs from earlier models of bursty human activity, which have primarily focused on individual-level mechanisms.
Common approaches include priority-queuing processes \cite{barabasi2005origin,vazquez2006modeling,gabrielli2007invasion}, Poisson dynamics \cite{malmgren2009universality,malmgren2008poissonian}, and preferential linking \cite{gonccalves2008human}.
These models treated bursty dynamics as an intrinsic property of isolated actors, largely overlooking the role of environmental influences. 
In contrast, our model shows how influence can propagate through implicitly connected domains and induce aligned bursty responses across coordinating individuals, providing a broader perspective on the origins of bursty behavior.
Beyond explaining the emergence of collaborative burstiness, the model also provides a theoretical account of when explicit connectivity is sufficient for coordination detection and when temporal coordination becomes integral to enable revealing the hidden community structure. (Fig.~\ref{fig:fig4_sim_nmi_vs_lambda}).

A natural question is whether coordination signals emerging from bursty temporal dynamics can be effectively concealed.
In online communication platforms, where timely responses are essential, masking coordination is inherently limited, as individuals tend to react promptly to external shocks.
While adversaries may attempt to obscure coordination by distributing actions over time or employing hidden agents, such strategies are often impractical. For instance, delayed financial transactions may trigger suspicion in anti-money laundering frameworks, and temporally dispersed actions can diminish the operational impact of coordinated attacks. These considerations suggest that efforts to conceal coordination may ultimately compromise the effectiveness of the coordinated activity itself.
Consider the supporting robustness analysis performed in our prior paper \cite{somin2025temporal}, demonstrating that even upon substantial activity omission, users' bursty similarity is maintained.

\add{It is also worth considering the different mechanisms through which coordination arises. 
Coordination may be explicit, when individuals intentionally act together to pursue a specific goal, as in influence campaigns. It may also be implicit, when individuals are influenced by the same environment and react to the same external events, without intending to coordinate. 
Examples include people who work together, share political goals, or respond to demonstrations, wars, terror attacks or natural disasters. 
In this work we considered both mechanisms. The Twitter influence campaigns and social spambots coordinate explicitly, and their labels were assigned independently of this study (Fig. \ref{fig:Fig2_Tw_Tel_block_pr_auc_comparison_sota}b,c). 
Wallets of the same service provider or same Telegram group members coordinate implicitly (Fig. \ref{fig:Fig2_Tw_Tel_block_pr_auc_comparison_sota}a,d). 
The inter-event bursty model recovers communities in both settings. 
Our generative model explains this result by showing that triggering among members of a latent community produces collaborative burstiness, whatever its origin (Fig.\ref{fig:fig3_simulations}). 
The model represents this triggering by fixed coupling weights, whose origin may differ between the two mechanisms. Under explicit coordination, the coupling may stem from a common organizer and remain stable, whereas under implicit coordination it may be induced by shared external events and vary as they unfold. Modeling the coupling induced by each mechanism may reveal the forces behind each type of coordination and allow distinguishing between them from temporal activity alone. The authors intend to pursue this direction in their future research.}

Our empirical study further distinguishes between structural and temporal manifestations of coordination. 
In the single domain setting, structural models generally outperform the temporal ones (Fig. \ref{fig:Fig2_Tw_Tel_block_pr_auc_comparison_sota}), likely since explicit interactions and neighborhood similarity remain informative. 
However, in the cross-domain setting, their performance drops significantly (Fig. \ref{fig:fig2_perf}), as explicit connectivity is absent and structural embeddings must rely only on local node environments, which may differ substantially across domains. 
While the inter-event bursty model outperforms all methods in both cases, this contrast highlights the dependence of structure-based approaches on observable connectivity.
This interpretation is reinforced by our generative model, which reveals a clear transition in detectability: structural methods perform best only when observable community structure is sufficiently dense (Fig. \ref{fig:fig4_sim_nmi_vs_lambda}).

This study models how latent connectivity in the control plane shapes coordination dynamics observed in the data plane, raising several directions for future research.
One important step is to develop more expressive generative models, such as mixed-membership block models, to better capture settings in which individuals participate in multiple communities. 
Furthermore, latent connectivity may have implications for resilience, centrality, and influence that are not apparent from explicit structure alone. Investigating its role in robustness under failures and attacks, in identifying influential nodes beyond observable links, and in shaping information spread could deepen our understanding of network evolution and coordination.
In addition to these theoretical directions, the present findings have practical implications for detecting hidden coordination in financial, social, and cyber domains. 
Since the proposed framework does not require direct observable links between participants, it may prove useful in encrypted, fragmented, or cross-domain environments where structure-based methods are inherently limited. This may support privacy-preserving detection of latent coordination, help identify cross-domain effects in which activity in one domain triggers responses in another, and strengthen early detection of adversarial behavior.

More broadly, this perspective may become increasingly relevant as a growing fraction of digital activity is generated not by humans, but by autonomous AI agents.
In such systems, coordination may arise without explicit links between agents, and content-based signals may also become less reliable as agents rapidly diversify narratives while pursuing their shared objectives. 
Under these conditions, temporal coordination signals of the kind studied here may provide an important complementary route for identifying hidden collective behavior.

\section{Materials and Methods}\label{sec:methods}
\subsection{Datasets}\label{ssec:datasets}
\subsubsection*{Financial markets data}
We consider the Ethereum Blockchain \cite{buterin2014next,somin2022remaining,somin2022beyond,somin2020network}
as our financial dataset. 
This \add{blockchain-based} \del{encrypted} financial ecosystem enables the trading of tens of thousands of different crypto-tokens, using an Ethereum wallet. 
Broadly, a crypto wallet is a digital
tool that securely stores and manages the user’s cryptocurrency holdings, allowing the
user to send, receive, and monitor their digital assets on Blockchain networks.
To establish ground truth for coordinating groups on the Ethereum Blockchain, we use data from a Blockchain explorer \cite{etherscan}, which serves as a public ledger interface, to retrieve metadata on Blockchain wallets. 
We tag the wallets based on their associated organization or service provider, forming groups that, by definition, engage in coordinated activity as part of the same entity.
We consider two different experimental settings over this dataset. 

\paragraph{Single domain setting:} 
Considering $5$ weekly experiments consisting of trading activity on top of the entire Ethereum Blockchain, encompassing the activity of $4$ coordinated groups consisting of a total of $121$ traders (see details in Table \ref{si:single_financial_dom_comms}, supplementary materials).
This setting contains temporal data on an individual level granularity and network data, where an edge $(u,v)\in E$ represents that user $u$ sold any crypto-token to user $v$.

\paragraph{Multi domain setting:}

Considering $5$ weeks of trading activity of $4$
coordinated groups, encompassing $97$ traders across $12$ financial trading markets, 
participating in a total of $38,917$ transactions (see details in supplementary Table \ref{si:multi_dom_comms}).
We refer to a \textit{financial trading market} $D^i_{\tau}$ as encompassing 
all of the trading activity related to the respective crypto-token $c_i$ during time period $[\tau, \tau+\Delta \tau ]$ where $\Delta \tau$ stands for single day length:
\begin{equation}
        D^i_{\tau} = \{u : u \text{ bought or sold } c_i \text{ in }[\tau, \tau+\Delta \tau ] \}
\end{equation}
This setting contains temporal data on an individual level granularity and network data, where an edge $(u,v)\in E_i$ represents that user $u$ sold crypto-token $i$ to user $v$.

\subsubsection*{Social platforms data}
The dataset contains the posting activity of profiles from across Twitter (X), Telegram, and Instagram, collected over two months. 
This dataset contains individual posting times, but lacks network data in the form of retweets, re-posts, likes and other connections.

\paragraph{Single domain setting:} 
In the single domain setting we analyze two experiments. 
First, we run an experiment on Telegram dataset. This dataset includes four Telegram groups, encompassing the posting activity of $14,409$ profiles.
We label a group of profiles as belonging to the same community if they post in the same Telegram group. 
The experiment on this dataset entailed analyzing six weekly activity snapshots of these users.
Secondly, we consider a Twitter influence-campaigns dataset, consisting of $731$ profiles pertaining to $4$ different state campaigns, participating in $361,734$ posts. 
\add{Finally, we consider a Twitter social-spambots dataset \cite{cresci2017paradigm}, consisting of three groups of spambots.
Each group promotes a single target, either a political candidate, a mobile app or Amazon products.
The experiment on this dataset entailed analyzing nine monthly activity snapshots, consisting of $4,910$ profiles which participate in $3,089,418$ posts. This dataset also records interactions. 
An edge $(u, v)\in E$ represents that profile $u$ retweeted, replied to or mentioned profile $v$. Consider further details in supplementary Tables 
\ref{si:single_dom_comms_telegram}, \ref{si:social_media_comms} and  \ref{tab:si_cresci_groups}.}

\paragraph{Multi domain setting:} 
We examine $32$ coordinated groups, encompassing $124$ profiles across Twitter, Telegram and Instagram (see details in Table \ref{si:SM_cd_comm}, supplementary materials). 
We label a group of profiles as belonging to the same community if their profile names, biographies, or other publicly available information (articles, Linktree) clearly indicate they belong to, represent, or work under the same organization.
The first stage of the community-tagging process was surfacing pairs of profiles with very similar names and affirming their relationship manually by reviewing their profiles.
Afterwards, we expanded the community with affiliates or subsidiaries of the profiles, which we found via biographical information, direct mentions, or in-platform suggestions.
The experiment on this dataset entailed analyzing six weekly activity snapshots of these users on top of the three social platforms.

\subsection{Burstiness based coordination detection}
We propose exploiting individual temporal data for detecting coordinating individuals across different domains.
Specifically, we analyze individual bursty patterns, manifested as the time difference between any two consecutive activities of each profile. Formally:
\begin{definition}\label{def:inter-event}
    Given a time period $[\tau, \tau+\Delta \tau]$ and a profile $u_d$ in domain $d$, we denote 
    the sequence of their activity times  $A^{u_d}_{\tau}\subset \left[\tau,\tau+\Delta \tau\right]$ by:
    \begin{equation}
        A^{u_d}_{\tau} = (t_0^{u_d},...,t_m^{u_d})
    \end{equation}
    An inter-event time period is defined as the time difference between two consecutive activities of $u_d$:
    \begin{equation}
        \Delta t_i^{u_d} = t_{i}^{u_d} - t_{i-1}^{u_d}
    \end{equation}
    The inter-event time sequence is defined by:
    \begin{equation}
        \mathcal{T}^{u_d}_{\tau}=(\Delta t_1^{u_d},...\Delta t_m^{u_d})
    \end{equation}
    The cumulative distribution function of the inter-event sequence is defined as:
    \begin{equation}
        Q^{u_d}_{\tau}(\Delta t) = \frac{|\add{\{}\delta \in \mathcal{T}^{u_d}_{\tau}: \delta \leq \Delta t \add{\}}|}{m}
    \end{equation} 
\end{definition}

The similarity between the established inter-event time distributions of any two profiles is estimated by the Kolmogorov-Smirnov (KS) statistic:  

\begin{definition}\label{def:bursty-model}
Let $u_{d_1}\in D_1^{\tau}$ and $v_{d_2} \in D_2^{\tau}$, and their corresponding inter-event time distributions $Q^{u_{d_1}}_{\tau}$ and $Q^{v_{d_2}}_{\tau}$. 
The KS-statistic is defined as the maximal difference between their distributions:
\begin{equation}
    KS_{\tau}(u_{d_1},v_{d_2})= \sup_{\Delta t} |Q^{u_{d_1}}_{\tau}(\Delta t)-Q^{v_{d_2}}_{\tau}(\Delta t)|
\end{equation}
\end{definition}
Next, we build a weighted \textit{similarity network}
\del{, with weights based on the established scores representing the similarity between individual bursty dynamics.}
\add{ on all pairs of profiles. 
The weights are min--max scaled within each snapshot applied to the KS distance:
\begin{equation}\label{eq:weights}
w^{\mathrm{sim}}_\tau(u,v)=\operatorname{minmax}\!\left(1 -\mathrm{KS}_\tau(u,v)\right).
\end{equation}
}

\subsection{Network partitioning}
\add{We build a weighted similarity network for each compared model that includes all node pairs, $m=|V_\tau|(|V_\tau|-1)/2$ in Definition \ref{def:def2_bursty_model}. 
This rule applies to every dataset, including the Twitter influence campaigns and Telegram datasets, which lack network data (Section \ref{ssec:datasets}). 
The inter-event model weights each pair by Eq. \eqref{eq:weights}, and the baselines by the min--max scaled cosine similarity of their embeddings (Section \ref{sec:baselines})}
We infer coordinated groups from each such similarity network using partition algorithms. 
The primary partition algorithm used throughout this study is the Louvain algorithm. 
In order to test whether our results depend on the choice of partitioning algorithm, we repeated the analysis with Leiden, Infomap, and spectral clustering, as elaborated below: 
\begin{enumerate}
    \item \textbf{Louvain} \cite{blondel2008fast}: A modularity-optimization method that iteratively groups nodes so as to increase the modularity of the partition.
    \item \textbf{Leiden} \cite{traag2019louvain}:  An extension of Louvain which adds a refinement step to improve the internal connectivity of communities and avoid poorly connected partitions.
    \item \textbf{Infomap} \cite{rosvall2008maps}: Identifies communities by minimizing the description length of random walks on the network.
    \item \textbf{\add{Regularized} Spectral Clustering} \cite{ng2001spectral}: 
     Constructs a graph Laplacian from the similarity matrix and partitions nodes according to the leading eigenvectors, so that nodes with similar connectivity profiles are embedded nearby before clustering. 
     \add{Unlike the other partitioning methods, spectral clustering requires the number of clusters as an additional parameter, which we set to the number of ground-truth communities. This parameter affects performance on sparse networks, since disconnected sets of nodes can occupy clusters that would otherwise separate the ground-truth communities \cite{vonluxburg2007tutorial}. 
     To mitigate this effect, we use regularised spectral clustering \cite{qin2013regularized}, which adds a small uniform weight to every pair of nodes. 
     This weight links the disconnected sets to the rest of the network, so that the clusters follow the similarity structure rather than the disconnected sets.}
\end{enumerate}

\subsection{Performance evaluation}\label{ssec:eval}
We evaluate the coordination detection performance by normalized mutual information (NMI) \del{ and}
\add{, the mutual information between the inferred partition and the ground-truth communities, normalized by the mean of their entropies \cite{danon2005comparing}:
\begin{equation}
\label{eq:nmi}
\mathrm{NMI}=\frac{2\sum_{i,j}\frac{n_{ij}}{n}\log\frac{n\,n_{ij}}{a_i b_j}}{-\sum_{i}\frac{a_i}{n}\log\frac{a_i}{n}-\sum_{j}\frac{b_j}{n}\log\frac{b_j}{n}},
\end{equation}
where $n_{ij}$ is the number of nodes in both inferred community $i$ and ground-truth community $j$, $a_i$ and $b_j$ are the sizes of these communities, and $n$ is the number of nodes.
NMI equals 1 for identical partitions and 0 for independent ones.}
\add{We also report the }adjusted Rand index (ARI),\del{which compare the inferred partition with the ground-truth communities. } 
\add{ the fraction of node pairs that both partitions place either in the same community or in different communities, corrected for chance agreement \cite{hubert1985comparing}:
\begin{equation}\label{eq:ari}
\mathrm{ARI}=\frac{\sum_{i,j}\binom{n_{ij}}{2}-\sum_{i}\binom{a_i}{2}\sum_{j}\binom{b_j}{2}\Big/\binom{n}{2}}{\frac{1}{2}\left[\sum_{i}\binom{a_i}{2}+\sum_{j}\binom{b_j}{2}\right]-\sum_{i}\binom{a_i}{2}\sum_{j}\binom{b_j}{2}\Big/\binom{n}{2}}.
\end{equation}
ARI equals 1 for identical partitions and has an expected value of 0 for random partitions with the same community sizes.
}

We also report \textit{modularity} \del{and homophily} of the inferred similarity networks to \del{respectively} quantify community separation \del{and the extent to which high-similarity edges connect nodes from the same ground-truth community.}.
\add{Modularity compares the edge weight within ground-truth communities with the weight expected in a random network with the same node weighted degrees \cite{newman2004analysis}:
\begin{equation}\label{eq:modularity}
Q=\frac{1}{2W}\sum_{u,v}\left(w_{uv}-\frac{d_u d_v}{2W}\right)\mathbf{1}\!\left[f(u)=f(v)\right],
\end{equation}
where $w_{uv}$ is the weight of the edge between nodes $u$ and $v$, $d_u=\sum_v w_{uv}$ is the $u$'s weighted degree, $W=\frac{1}{2}\sum_u d_u$ is the total edge weight, and $f(u)$ is the ground-truth community of $u$.}
\add{We further report \textit{weighted homophily}, the share of edge weight in these networks that connects nodes from the same ground-truth community:
\begin{equation}\label{eq:homophily}
h^{(w)}=\frac{\sum_{(u,v)\in E} w_{uv}\,\mathbf{1}\!\left[f(u)=f(v)\right]}{\sum_{(u,v)\in E} w_{uv}},
\end{equation}.
Both measures are computed on the weighted similarity network from which the communities of each model are inferred, with the network's edges as $E$ and their weights as $w_{uv}$.}
Additionally, we formulate evaluation also as a pairwise same-community prediction task, where each node pair is labeled positive if the two nodes belong to the same ground-truth community and negative otherwise. 
For this setting we report \add{the areas under the receiver operating characteristic curve (}ROC-AUC\add{)} and \add{the precision--recall curve (}PR-AUC\add{)}, computed from the pairwise similarity scores produced by each method.

In the predictive setting, the prediction task is node-based, where each candidate future node is assigned a score reflecting its inferred likelihood of belonging to the target community, and ROC-AUC and PR-AUC are computed against future membership labels, additionally to NMI and ARI evaluated over the future network. 
Furthermore, in the predictive experiment, we evaluate cumulative coverage.
For each prediction horizon $\tau$, labels are inferred for nodes in 
$C_{\tau}=V_{t_0+\tau}\setminus V_{t_0}$ using the prediction rule defined in Def.~\ref{def:prediction_rule} on the predictive similarity network $H^{(k)}_{t_0,\tau}$. 
We denote the resulting predicted community of node $v$ by $\hat{f}_{\tau}(v)$.
Each candidate node $v\in C_{\tau}$ is assigned a prediction score $s_{\tau}(v)$, given by the total vote weight supporting its predicted label, and we denote by $P_M(t_0,\tau)$ the set of the $M$ highest-scoring candidate nodes.
A node is counted as discovered if its predicted label matches its ground-truth community label (denoted by $f_{\tau}(v)$).
We define cumulative coverage up to horizon $\Delta t$ as:
\begin{equation}
    \mathrm{Coverage}(\Delta t, t_0)
=
\frac{
\left|\bigcup_{\tau \leq \Delta t} 
\left\{v \in P_M(t_0,\tau) :
\hat{f}_{\tau}(v) = f_{\tau}(v)
\right\}\right|
}{
\left|\bigcup_{\tau} C_{\tau}\right|
}
\end{equation}

\add{
\subsection{Statistical analysis}\label{sec:stats}
Each experiment consists of several time snapshots, and we treat each snapshot as one observation. 
Within a snapshot, we average each evaluation measure over the runs of the partitioning algorithm with different random seeds, so that repeated runs on the same data do not count as separate observations. 
Every score is then reported as the mean and standard error over snapshots. 
Since all models are evaluated on the same snapshots, we compare the inter-event bursty model with each baseline by a paired $t$-test over snapshots. 
The test is one-sided, since our hypothesis is that the inter-event bursty model scores higher, and we call a difference significant when $p<0.05$.
We apply the same test to every evaluation measure in the main setting, and at each network density, Louvain resolution and partitioning algorithm of the sensitivity analyses.
}

\subsection{Comparison to Baseline Models}\label{sec:baselines}
We compare the coordination detection performance of the inter-event bursty model to various state-of-the-art models.

\subsubsection{Structure-based Models}
For the coordination detection within a single platform setting, we compare against three baseline models, which rely on explicit structural data. 
\begin{enumerate}
\item\textbf{node2vec}\cite{grover2016node2vec}
   A node embedding method extending DeepWalk by introducing a biased random walk strategy, allowing it to explore local (depth-first) and global (breadth-first) neighborhoods. 
\item\textbf{graphGAN}\cite{wang2018graphgan} a generative adversarial framework for graph representation learning, where a generator models the underlying connectivity distribution of nodes and a discriminator distinguishes between real and generated edges. Through adversarial training, it learns node embeddings capturing local and global graph structures.    
\item \textbf{REGAL\cite{heimann2018regal}} A spectral method learning node embeddings using network topology and nodes’ features.
\add{\item \textbf{CTDNE\cite{nguyen2018continuous}} 
A node embedding method extending random-walk embeddings \cite{grover2016node2vec} to networks with timestamped interactions. 
Its random walks are time-respecting, where each step follows an interaction occurring later than the previous one.}
\add{\item \textbf{HTNE\cite{zuo2018embedding}} 
A node embedding method modeling the formation of each node's neighborhood as a Hawkes process  \cite{hawkes1971spectra}, in which past interactions, weighted by their recency, raise the likelihood of new ones.}
   \end{enumerate}

After calculating node embeddings by each of the above structural models, we build a weighted \textit{similarity network} associated with each model, with weights based on cosine similarity between any pair of node embeddings. 
We then apply the Louvain community detection algorithm \cite{blondel2008fast} in order to detect coordinating groups. 
Importantly, in the cross-domain setting, no explicit interaction edges are observed between nodes from different domains. 
As a result, the structural models were used to encode each user--domain pair from the local structure of its own interaction network. 
We then computed pairwise similarities between the resulting structural representations across all user--domain pairs, yielding a weighted cross-domain similarity network. 
This construction tests whether latent coordination is reflected in similarity between users' within-domain structural environments.

\subsubsection{Temporal Models}

We compared the proposed inter-event bursty model against four state-of-the-art foundation models for time-series analysis:
\begin{enumerate}
    \item \textbf{GPT4TS \cite{zhou2023one}} adapts pre-trained language models to time-series analysis by treating temporal sequences analogously to textual inputs.

    \item \textbf{PatchTST \cite{nie2023a}} is a transformer-based model for long-term multivariate time-series forecasting that represents input sequences as subseries-level patches.

    \item \textbf{Chronos \cite{ansari2024chronos}} is a family of pre-trained probabilistic time-series models that tokenizes temporal data through scaling and quantization, enabling the use of language-model architectures for forecasting and representation learning.

    \item \textbf{Moment \cite{goswami2024moment}} is a family of foundation models for general-purpose time-series analysis, trained across diverse datasets to support tasks including forecasting, classification, anomaly detection, and imputation.
\end{enumerate}
 These models are large pre-trained sequence encoders, typically based on transformer architectures \cite{raffel2020exploring,vaswani2017attention}, developed to learn temporal representations from diverse domains. 
Although they were introduced primarily for forecasting and related time-series tasks, the latent representations they produce are designed to capture broad temporal structure, including persistence, burstiness, periodicity, and longer-range dependence. 
Such features could, in principle, also contain signals relevant to coordination. 
All four models have also been reported to support zero-shot use, which is consistent with our unsupervised coordination-detection setting.
Therefore, we used these models as temporal baselines to test whether coordinated behavior can be recovered from generic learned sequence representations.

To ensure a controlled comparison, we evaluated all temporal baselines using the same downstream pipeline. 
After extracting user-level activity sequences within each time window, each sequence was aligned to the required model input length by left-padding or truncation ($N=512$), and then passed through the corresponding pre-trained model.
We used batch sizes of $64$ for Chronos, Moment, and PatchTST, and $16$ for GPT4TS, to accommodate GPU memory constraints. 
We applied mean pooling to convert the model output into a single embedding vector per user. Next, we computed pairwise similarities between individuals using cosine similarity, and the resulting weighted similarity network was partitioned using the Louvain clustering algorithm \cite{blondel2008fast}.

\paragraph{Data Availability}
The dataset analyzed during the current study is available at
\url{https://doi.org/10.7910/DVN/RX3LEG}.


\bibliography{community_bib}

\paragraph{Funding Acknowledgment}
Research was sponsored by the United States Air Force Research Laboratory and the Department of the Air Force Artificial Intelligence Accelerator and was accomplished under Cooperative Agreement Number FA8750- 19-2-1000. The views and conclusions contained in this document are those of the authors and should not be interpreted as representing the official policies, either expressed or implied, of the Department of the Air Force or the U.S. Government. The U.S. Government is authorized to reproduce and distribute reprints for Government purposes notwithstanding any copyright notation herein.

\paragraph{Author contributions}
Conceptualization: SS\\
Methodology: SS, TC\\
Visualization: SS\\
Supervision: SS\\
Writing—original draft: SS\\
Writing—review \& editing: AP, JK

\paragraph{Competing interests:} 
Authors declare that they have no competing interests.

\end{document}